\documentclass[sigconf, screen]{acmart}

\setcopyright{none}
\renewcommand\footnotetextcopyrightpermission[1]{}

\usepackage{amsmath}
\usepackage{algorithm}
\usepackage[noend]{algpseudocode}
\usepackage{amsthm}

\newtheorem{lemma}{Lemma}

\makeatletter
\renewcommand{\@mkauthors@iii}{%
  \global\setbox\mktitle@bx=\vbox{%
    \unvbox\mktitle@bx
    \par\medskip
    \centering
    {\Large
      Jubo Xu\textsuperscript{1},
      Zhenyu Cai\textsuperscript{1,2}, and
      Hongxiang Fan\textsuperscript{1}\par
    }
    \vspace{4pt}
    {\large
      \textsuperscript{1}Imperial College London
      \qquad
      \textsuperscript{2}Quantum Motion\par
    }
    \bigskip
  }%
}
\makeatother

\begin{document}

\title{Online Logical-Ambiguity Estimation and Postselection for
Fault-Tolerant Quantum Computing}

\author{Jubo Xu}
\email{jx1820@ic.ac.uk}
\affiliation{%
  \institution{Imperial College London}
  \city{London}
  \country{United Kingdom}
}

\author{Zhenyu Cai}
\email{z.cai1@imperial.ac.uk}
\affiliation{%
  \institution{Imperial College London}
  \city{London}
  \country{United Kingdom}
}
\affiliation{%
  \institution{Quantum Motion}
  \city{London}
  \country{United Kingdom}
}

\author{Hongxiang Fan}
\email{hongxiang.fan@imperial.ac.uk}
\affiliation{%
  \institution{Imperial College London}
  \city{London}
  \country{United Kingdom}
}
\renewcommand{\shortauthors}{Xu et al.}

\begin{abstract}
In fault-tolerant quantum computing (FTQC), information about the
reliability of logical outcomes can guide both quantum execution
and classical post-processing. Such soft information is typically
obtained from decoding or trained models, which can delay its
availability or require adaptation across different codes,
protocols, and noise models. We introduce \textbf{PGE}, a method for estimating logical
ambiguity directly from streaming syndromes without decoding
or model training. PGE combines syndrome-guided fault exploration
with incremental linear algebra to identify fault configurations
that produce the same syndrome but have different logical effects.
It operates on general detector error models (DEMs), reports
ambiguity separately for each logical observable, and allows the
extent of fault exploration to be configured. A dedicated hardware
architecture accelerates this computation as syndromes arrive,
supporting online decisions during quantum execution. The resulting soft information could inform downstream decoding,
quantum error mitigation in error-corrected circuits, and adaptive
fault-tolerant protocols. In this work, we focus on its application
to post-selection. PGE can further filter shots accepted under
a protocol's existing post-selection rules, reducing the logical
error rate (LER) by $39.3\times$ while rejecting $15.0\%$ of shots
in a representative colour-code memory experiment. PGE can also
serve as the first tier before decoder-based confidence estimation,
avoiding downstream decoding for shots rejected during execution.
In magic-state cultivation, this saves $6.1\%$ of decoder calls at
$90\%$ acceptance with comparable LER. More significantly, PGE can
replace a protocol's prescribed reject-on-detection rule, enabling
a tunable rejection--LER trade-off and allowing previously discarded
shots to be reconsidered without modifying the quantum circuit.
In fold-transversal magic-state cultivation, this reduces rejection
by $14.8$ percentage points at nearly unchanged LER.
FPGA timing simulations show that PGE meets every syndrome-round
deadline at $1\,\mathrm{ms}$ intervals across all tested
configurations, with selected smaller instances also meeting
$1\,\mu\mathrm{s}$ intervals.
The source code for PGE is publicly available at
\url{https://github.com/Jubo-Xu/PGE}.
\end{abstract}

\maketitle

\pagestyle{plain}

\section{Introduction}
\label{sec:introduction}
Fault-tolerant quantum computing (FTQC) aims to execute reliable logical
operations despite noisy physical
components~\cite{10.1145/258533.258579}.
Quantum error correction (QEC) protects logical information through
redundant encoding and repeated measurements~\cite{Roffe_2019}.
Recent FTQC proposals increasingly use \emph{post-selection}: discarding
selected execution attempts, or shots, based on measurement information
to reduce the logical error rate (LER) of retained outputs.
Applications include magic-state
preparation~\cite{Li_2015,Litinski2019magicstate,
gidney2024magicstatecultivationgrowing}, error-detected logical circuit
sampling~\cite{Bluvstein2024}, and logical memories~\cite{Lee_2026}.
Post-selection requires retries: higher rejection rates mean more
attempts, while slower rejection decisions delay restarting discarded
shots. Both increase the time needed to obtain an accepted output.
Its effectiveness therefore depends on \emph{which shots are rejected},
\emph{how many are rejected}, and \emph{how early rejection decisions
become available}.

Confidence-based post-selection estimates logical reliability to
identify shots worth retaining. Existing estimators rely on decoding
results or trained models~\cite{Hutter_2014,Lee_2026,
haug2026machinelearnedsyndromepostselectionreliable,
carty2026graphneuralpostselectionquantum}.
These dependencies can delay rejection or require model adaptation
when configurations change. Both limitations motivate a just-in-time post-selection approach that assesses logical reliability as syndromes arrive, without waiting for decoding or
requiring model training. 

We therefore propose \textbf{PGE}, a just-in-time postselector built
on online logical-ambiguity evaluation and a customized hardware
architecture. Given a detector error model (DEM) and arriving syndromes,
PGE searches local fault spaces for competing explanations with
different logical outcomes. To maintain ambiguity information online, it uses incremental linear
algebra to update prior results rather than recompute from scratch.
A configurable exploration budget makes the search tunable, trading
computational cost against the extent of ambiguity detection.
Per-observable ambiguity flags further support finer-grained
post-selection. To keep pace with incoming syndrome rounds and enable
early termination during quantum execution, our hardware accelerates
DEM access and algebraic processing, with configurable connectivity
and fault weights supporting different codes, protocols, and noise models.

PGE's value lies not only in how it provides online ambiguity but also in how we use that information to enhance post-selection.
For example, a baseline protocol may already discard shots according to prescribed rules, such as \emph{direct post-selection} that rejects a shot whenever a designated detector fires, as in state
injection~\cite{Li_2015,gidney2023cleanermagicstateshook} and magic-state cultivation~\cite{gidney2024magicstatecultivationgrowing}.
PGE can enhance this by further filtering shots that
satisfy the baseline protocol's prescribed rules. Applying this filtering online as the
first tier of a two-tier workflow avoids downstream confidence
estimation for shots rejected by PGE.
\textbf{More significantly, we also use PGE to redesign post-selection
within the protocol itself.}
Replacing its direct-rejection rule allows shots previously excluded
solely by detector firing to be reconsidered using logical ambiguity.
Keeping the quantum circuit and other protocol conditions unchanged,
this opens a design space for the protocol's own post-selection rule:
a fixed reject-on-detection policy becomes tunable in rejection rate
and accepted-shot LER, while retaining early termination.

We evaluate PGE across surface-code, color-code, and qLDPC memories,
as well as magic-state cultivation. As an additional filter, it reduces
accepted-shot LER by $39.3\times$ while rejecting 15.0\% of shots for
color-code $d=3$ at $p=10^{-3}$.
Replacing direct post-selection in fold-transversal cultivation reduces
rejection by 14.8 percentage points at nearly unchanged LER.
FPGA timing simulations show that all tested configurations meet every
round deadline at $1\,\mathrm{ms}$ syndrome intervals, relevant to
neutral-atom architectures; selected smaller instances also meet
$1\,\mu\mathrm{s}$ intervals relevant to superconducting processors. In summary, this work makes three contributions:
\begin{itemize}
    \item \textbf{A just-in-time logical-ambiguity algorithm} operating on
    general DEMs without decoding or training, with tunable exploration
    and per-observable outputs.

    \item \textbf{A configurable hardware architecture} enabling
    low-latency execution through parallel DEM access and incremental
    evaluation, validated on FPGA.

    \item \textbf{Redesigning post-selection within FTQC protocols.}
    We use PGE to replace a baseline protocol's fixed direct-rejection
    rule, opening a design space for its own post-selection policy rather
    than only filtering its accepted shots. This enables tunable
    rejection--LER tradeoffs without changing the quantum circuit.
\end{itemize}
\section{Background and Motivation}
\begin{figure}[t]
    \centering
    \includegraphics[width=\linewidth]{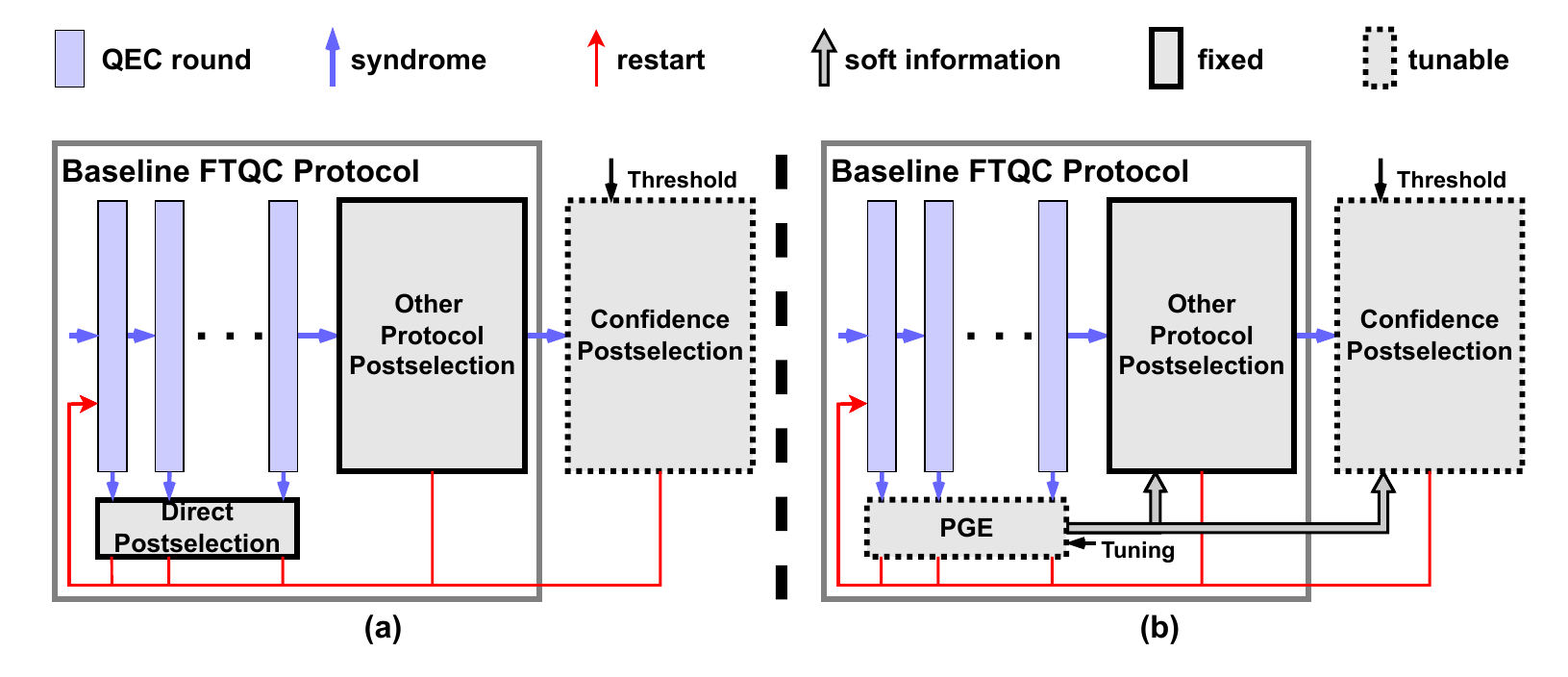}
    \caption{Post-selection in FTQC: (a) conventional workflow; (b) PGE-enabled workflow.}
    \label{fig:postselective FTQC}
\end{figure}
\subsection{Background}
\subsubsection{Quantum Error Correction and Fault Tolerance}
Quantum error correction (QEC) protects logical qubits by encoding them into redundant blocks of physical qubits. Stabilizer measurements reveal error syndromes without directly measuring the encoded logical information~\cite{gottesman1997stabilizercodesquantumerror}. Major code families include surface~\cite{fowler2012surface}, color~\cite{Bombin_2006}, and high-rate quantum low-density parity-check (qLDPC) codes~\cite{Breuckmann_2021}. Because gates, measurements, and idle qubits are all subject to noise, syndrome extraction is repeated over multiple rounds~\cite{dennis2002topological}, and a classical decoder interprets the measurement record to determine corrections. Fault-tolerant quantum computing (FTQC) extends this protection to logical gates, state preparation, and measurement through constructions that control error propagation, enabling reliable logical operations despite imperfect physical components~\cite{Litinski2019gameofsurfacecodes}.
\subsubsection{Detector Error Models}
\label{sec:background:DEM}
A quantum circuit together with a specified noise model induces a detector error model (DEM)~\cite{Gidney2021stimfaststabilizer,Higgott2025sparseblossom}, describing fault probabilities and their effects on detectors and logical observables. A detector checks whether a parity of measurement outcomes matches its expected noiseless value; a mismatch is a detection event. For \(n_d\) detectors, \(n_f\) fault mechanisms, and \(n_\ell\) logical observables, the DEM can be represented by a parity-check matrix \(H\in\mathbb F_2^{n_d\times n_f}\) and a logical-action matrix \(L\in\mathbb F_2^{n_\ell\times n_f}\). Here, \(H_{d,f}=1\) if fault \(f\) flips detector \(d\), and \(L_{j,f}=1\) if it flips observable \(j\), where $1 \le d \le n_d$, $1 \le f \le n_f$, and $1 \le j \le n_\ell$. A fault vector \(e\in\mathbb F_2^{n_f}\) produces the detector syndrome \(s=He\) and logical flips \(\ell=Le\). Equivalently, \(H\) defines a detector–fault bipartite graph, with an edge between \(d\) and \(f\) whenever \(H_{d,f}=1\).
\subsubsection{QEC Decoding}
\label{sec:background:decoding}
Given syndrome $s$, decoding aims to infer the logical flips caused by
the underlying faults. Maximum-likelihood decoding selects the logical
class with the highest total probability over configurations satisfying
$He=s$~\cite{beni2025tesseractsearchbaseddecoderquantum}. A common approximation selects the most probable configuration,
equivalently minimizing its weight under independent fault priors:
\begin{equation}
    \hat e = \arg\min_{He'=s} W(e'),
    \quad
    W(e') = \sum_f w_f e'_f,
    \quad
    w_f = \log\frac{1-p_f}{p_f},
\end{equation}
where $p_f$ denotes the prior occurrence probability of fault mechanism $f$, as specified by the circuit noise model.
Decoding succeeds if $L\hat e=Le$. Common algorithms include
minimum-weight perfect matching (MWPM)~\cite{Higgott2025sparseblossom,microblossom} for graph-like DEMs and belief
propagation (BP) variants for general DEMs~\cite{Panteleev2021degeneratequantum,muller2025improvedbeliefpropagationsufficient}, with trade-offs
among accuracy, latency, and computational cost.

\subsubsection{Post-selection in FTQC}
\label{sec:background:postselection}

For a given FTQC protocol, post-selection can improve the logical error
rate (LER) of accepted outputs by discarding shots based on measurement
information, at the cost of reduced acceptance and additional retries.
Fig.~\ref{fig:postselective FTQC}(a) summarizes a workflow that
distinguishes a baseline protocol's prescribed acceptance rules from
additional confidence-based filtering. The illustrated modules may
appear individually or in combination.

Within the baseline protocol, we highlight \textbf{direct post-selection},
a general reject-on-fire rule that requires no decoding and enables
online termination as designated detector results become available.
The detectors themselves encode circuit-specific measurement relations,
including parities from syndrome-extraction rounds and dedicated flag
measurements. Examples include postselected state
injection~\cite{Li_2015,gidney2023cleanermagicstateshook} and
magic-state cultivation~\cite{gidney2024magicstatecultivationgrowing,gpvl-lg4c}. \textbf{Other protocol post-selection} encompasses the remaining protocol-specific acceptance conditions. For example, encoded magic-state
distillation~\cite{Litinski2019magicstate} combines logical measurement
outcomes into error-detecting parity checks and retains outputs only when
the required checks pass. The underlying QEC decoding and Pauli-frame
corrections are used to interpret these logical outcomes. Rotation-state
preparation~\cite{PhysRevX.15.021057,choi2023faulttolerantnoncliffordstate}
may instead select a measurement branch that produces the intended
resource state, even when fault-free execution has multiple possible
branches. Together, these rules define which outputs the baseline
protocol accepts. Beyond these baseline acceptance rules, additional confidence-based
filtering can further suppress output errors, as discussed next.

\subsubsection{Confidence-based Post-selection}
\label{sec:background:confidence}
It estimates shot reliability from syndrome
or decoding information and applies a tunable rejection threshold,
providing different acceptance--LER tradeoffs. When added to a baseline
protocol, it further filters outputs satisfying the original acceptance
conditions. Examples include filtering following
cultivation's escape stage~\cite{gidney2024magicstatecultivationgrowing},
as well as filtering otherwise non-postselected surface-code or qLDPC
memory experiments~\cite{Lee_2026,PRXQuantum.5.010302}. Its placement
outside the baseline protocol in Fig.~\ref{fig:postselective FTQC}(a)
denotes this additional filtering role, rather than requiring evaluation
only after execution. Existing methods broadly fall into two categories.

\textbf{Decoder-derived methods} extract reliability information from
decoding results or intermediate states. For example, the complementary
gap~\cite{Hutter_2014} compares minimum fault weights for opposite
logical outcomes:
$G_j(s)=|E_j^{(0)}(s)-E_j^{(1)}(s)|$, where
$E_j^{(b)}(s)=\min\{W(e):He=s,\,(Le)_j=b\}$.
A larger gap indicates stronger preference for one outcome.
Lee et al.~\cite{Lee_2026} construct heuristic scores by aggregating the
sizes or total log-likelihood-ratio weights of decoder-generated error
clusters, rejecting shots with larger cluster statistics.
Argument reweighting~\cite{sv11-f78l} penalizes previous corrections
through modified fault weights and accepts shots when repeated decoding
preserves the logical prediction.
\textbf{Learning-based methods} train models to produce reliability scores~\cite{dentelski2026neuralnetworkdecoderconfidence,bhambay2026adaptiveabortingschemesquantum}.
Haug et al.~\cite{haug2026machinelearnedsyndromepostselectionreliable}
distinguish syndromes generated under low- and high-noise conditions,
using the classifier output as a rejection score.
Carty et al.~\cite{carty2026graphneuralpostselectionquantum} use graph
neural networks to predict decoder success from syndromes, supplemented
by BP posteriors for qLDPC codes.

\subsection{Motivation}
\label{sec:motivation}

\subsubsection{The Need for Online Logical Ambiguity}
\label{sec:motivation:limitations}
During FTQC execution, logical-reliability information can guide whether
to continue a shot, retain its outputs, or invoke further processing.
Existing post-selection mechanisms provide complementary capabilities.
\textbf{Direct post-selection} supports immediate decisions from detector
events, but does not distinguish their logical consequences: a detection
event need not imply a logical failure.
\textbf{Confidence-based post-selection} demonstrates the value of finer
reliability information, enabling adjustable acceptance--LER tradeoffs.
However, decoder-derived methods depend on decoding results or
intermediate states~\cite{Hutter_2014,Lee_2026,sv11-f78l}, tying information
availability to decoder progress. Learning-based methods avoid decoding
during inference but depend on representative training data; changes in
the code, protocol, or noise conditions may require revalidation or
retraining~\cite{haug2026machinelearnedsyndromepostselectionreliable,
carty2026graphneuralpostselectionquantum}. Methods trained to predict
decoder success additionally depend on the chosen decoder.
\begin{center}
\fbox{%
\parbox{\dimexpr\linewidth-2\fboxsep-2\fboxrule\relax}{%
\textbf{Challenge: Tunable online logical ambiguity evaluation.}
Can we obtain tunable logical-ambiguity information directly from a DEM
and arriving syndromes, without decoding or model training?
}}
\end{center}
PGE addresses this challenge for arbitrary DEM through an efficient linear-algebra based algorithm, with a configurable
exploration budget.

\subsubsection{From Ambiguity Information to Acceptance Policies}
\label{sec:motivation:opportunities}

PGE provides online logical-ambiguity information that could be used for different execution
decisions and downstream processing. Here, we focus on its use for
post-selection, from additional filtering to redesigning the baseline
acceptance policy.

\noindent\textbf{\textit{Filtering under existing protocol rules:}}
As with conventional confidence-based post-selection, PGE can
further filter shots while retaining the baseline acceptance conditions.
Its online evaluation enables early termination(Sec.~\ref{sec:evaluation:case A}), and per-observable
information supports finer-grained policies where the task permits them(Sec.~\ref{sec:evaluation:per-logical}).
This use further restricts the baseline's accepted-shot set: shots
rejected by its original rules remain excluded.

\smallskip
\noindent\textbf{\textit{Reusing information across stages:}}
Ambiguity information can also serve as additional soft information for
downstream decoding or confidence estimation. A simple instance is a
two-tier workflow: PGE rejects selected shots early, and surviving
shots proceed to an existing confidence filter
(Sec.~\ref{sec:evaluation:case C}). This configuration uses only its
binary screening decision; richer integration of ambiguity information
offers further opportunities for coordinating decisions across stages.

\smallskip
\noindent\textbf{\textit{Redesigning the protocol's acceptance policy:}}
\emph{Must ambiguity-based selection remain an additional filter on the
shots accepted by the baseline protocol?}
Within the baseline protocol, direct post-selection offers a fixed operating point for a given
detector mask, and its rejection rate can grow rapidly as more detectors
are monitored. Instead of preserving this restriction, we can replace
the designated reject-on-fire rule with a tunable ambiguity-based policy,
while retaining the quantum circuit and other acceptance conditions,
as illustrated in Fig.~\ref{fig:postselective FTQC}(b).
Shots previously rejected solely by detector firing can then be
reconsidered. This opens a protocol-level design space of alternative
acceptance policies, with different rejection--LER operating points and
early-termination behavior (Sec.~\ref{sec:evaluation:case B}).
These choices also create opportunities for future compilation,
scheduling, and protocol co-design.

\subsubsection{Realizing Just-in-Time Evaluation}
\label{sec:motivation:jit}
PGE evaluates ambiguity incrementally, but its classical implementation must keep pace with syndrome arrival. The available processing time is set by the syndrome-round interval: approximately \(1\,\mu\mathrm{s}\) in superconducting processors~\cite{GoogleQuantumAIandCollaborators:2024efv} and millisecond-scale in representative neutral-atom architectures~\cite{Bluvstein2024}. Processing backlogs or excessive decision latency can therefore prevent an algorithmically early rejection from saving quantum execution time.
\begin{center}
\fbox{%
\parbox{\dimexpr\linewidth-2\fboxsep-2\fboxrule\relax}{%
\textbf{Challenge: Keeping classical processing within the quantum
execution timescale.}
How can we implement PGE with sufficient throughput and low decision
latency, while retaining its applicability across different DEMs?
}}
\end{center}
We address this challenge with dedicated hardware that accesses DEM
connectivity in parallel and reuses intermediate computation across
syndrome updates, reducing the work required for each ambiguity decision.
The architecture is configurable for different DEMs, allowing the same
hardware to serve different codes, protocols, and noise models.

\section{PGE Algorithm}
PGE estimates logical ambiguity as syndromes arrive. Its central observation is that two degenerate fault configurations with the same syndrome differ by a parity-check nullspace vector whose nonzero logical action distinguishes their logical classes. To approximate this ambiguity without searching the full fault space, PGE greedily grows syndrome-seeded clusters using virtual weights that combine fault priors with accumulated distances propagated through cluster boundaries, pausing when required detector outcomes are unavailable. Within each cluster, incremental linear algebra via reduced row-echelon form (RREF) tracks syndrome consistency and constructs nullspace basis vectors as clusters grow and merge. These vectors' logical actions then determine per-observable binary gaps for just-in-time post-selection.

\subsection{Problem Formulation}

Logical ambiguity arises when two fault configurations explain
the same syndrome but have different logical actions.
For a given syndrome $s$, consider two degenerate fault
configurations $e$ and $e'$ satisfying $He=He'=s$.
Their difference $z=e\oplus e'$ satisfies
\begin{equation}
    Hz = H(e\oplus e')=He\oplus He'=s\oplus s=0,\qquad Lz=Le\oplus Le'.
    \label{eq:pge-logical-difference}
\end{equation}
Thus, the two configurations belong to distinct logical classes
if and only if $Lz\ne0$.
Conversely, any $z\in\ker H$ maps a syndrome-compatible
configuration $e$ to another configuration $e\oplus z$
with the same syndrome.
For a particular logical observable $j$, the corresponding
condition is $(Lz)_j=1$.
This equivalence reduces ambiguity detection to the following
algebraic problem:

\noindent
\(\bullet\)\enspace
\textit{\textbf{\textsc{PROBLEM}:}
Identify nullspace vectors with nonzero logical action.}

However, the global nullspace $\ker H$ depends only on the DEM
and cannot alone distinguish observed syndromes.
Enumerating its vectors is also exponential in its dimension.
To obtain a tractable, syndrome-dependent ambiguity estimate,
we therefore restrict exploration to local fault spaces guided
by the observed syndrome and fault priors.
Inspired by LSD's localization of linear-algebraic
decoding~\cite{hillmann2025lsd}, we organize this exploration
through syndrome-seeded clustering and exact local linear algebra.
For just-in-time execution, clusters grow and merge as the
required detector outcomes become available.

Each cluster $C$ contains absorbed faults $F_C$ and detectors
$D_C$, comprising their full detector support and the seed
detectors, with
\begin{equation}
    H_C=H[D_C,F_C],\qquad
    L_C=L[:,F_C],\qquad
    s_C=s[D_C].
    \label{eq:pge-local-system}
\end{equation}
Since $D_C$ contains the full support of $F_C$, padding
$z_C\in\ker H_C$ with zeros outside $F_C$ yields
$z\in\ker H$ with $Lz=L_Cz_C$.
Linear combinations of these extended vectors also remain
in $\ker H$.
A cluster is valid if $H_Ce_C=s_C$ is solvable.
For any solution $e_C$, a vector $z_C\in\ker H_C$ with
$L_Cz_C\ne0$ gives an alternative explanation $e_C\oplus z_C$
with a different logical action.
Thus, local exploration preserves the global nullspace
constraint, while restricting which fault spaces are examined.
Within this approximation, the problem therefore reduces
to the following local task:

\noindent
\(\bullet\)\enspace
\textit{\textbf{\textsc{PROBLEM}:}
Construct syndrome-guided clusters and detect logically
nontrivial nullspace vectors within each valid cluster.}

Explicitly enumerating and storing all vectors in $\ker H_C$
would require $2^{k_C}$ vectors, where $k_C=\dim\ker H_C$.
However, detecting logical ambiguity requires only the $k_C$
vectors of a basis:
\begin{lemma}[Basis sufficiency]
\label{lem:pge-basis-sufficiency}
Let the columns of $Z_C$ form a basis of $\ker H_C$.
Then $\exists z_C\in\ker H_C\setminus\{0\}:\ L_Cz_C\ne0
    \quad\Longleftrightarrow\quad
    L_CZ_C\ne0.$
\end{lemma}
\begin{proof}
Every nonzero $z_C$ has the form
$Z_C\alpha, \alpha\in\mathbb F_2^{k_C}\setminus\{0\}$.
If $L_CZ_C=0$, then $L_Cz_C=L_CZ_C\alpha=0$ for all $z_C$.
Conversely, $L_CZ_C\ne0$ means that at least one basis vector
has nonzero logical action.
\end{proof}
The same result holds for each logical observable separately
by selecting the corresponding row of $L_C$.
Thus, maintaining a basis suffices to detect logical ambiguity
within each valid cluster.
Combined with the just-in-time requirement, this further
reduces the problem to online cluster and basis maintenance:

\noindent
\(\bullet\)\enspace
\textit{\textbf{\textsc{PROBLEM}:}
Grow and merge clusters online while maintaining syndrome
consistency and a nullspace basis for each cluster.}

Then, section~\ref{sec:algorithm:clustering} describes just-in-time
cluster growth and merging.
Section~\ref{sec:algorithm:RREF} develops incremental RREF
updates to track syndrome consistency and maintain nullspace
bases as clusters evolve.

\subsection{Just-in-Time Clustering}
\label{sec:algorithm:clustering}
\begin{algorithm}[t]
\caption{Just-in-Time Prior Gap Estimation(PGE)}
\label{alg:pge}
\small
\algrenewcommand\algorithmicrequire{\textbf{Input:}}
\algrenewcommand\algorithmicensure{\textbf{Output:}}
\begin{algorithmic}[1]
\Require DEM $(H,L,w)$, arrival rounds $\tau$, syndrome stream $(s_t)$,
         batch size $\beta$, overgrowth steps $\eta$, policy $P$
\Ensure \textsc{Accept} or \textsc{Reject}
\Statex \textbf{Cluster state:}
    $(D_C,F_C,\partial C,\mathrm{RREF}_C,
      \mathit{valid},\mathit{left},\mathit{wake})$

\Function{Seed}{$d,t$}
    \State $\mathrm{dist}[d]\gets 0$
    \State \Return $(\{d\},\varnothing,\{d\},
        \mathrm{RREF.Init}(d,1),\mathrm{false},0,t)$
\EndFunction

\State $\mathcal C,S\gets\varnothing,\quad
        \mathrm{dist}[\cdot]\gets\infty,\quad g\gets g_{\mathrm{init}}$
\For{each round $t$ as its syndrome $s_t$ is received}
    \State $S\gets S\cup s_t,
            \quad \mathcal C\gets\mathcal C\cup
        \{\Call{Seed}{d,t}\mid d\in\operatorname{supp}(s_t)\}$
    \Statex \hspace{\algorithmicindent}\textit{\# Just-in-Time Clustering}
    \While{$\exists\,C\in\mathcal C:
        C.\mathit{wake}\le t \land
        (\neg C.\mathit{valid}\lor C.\mathit{left}>0)$}

        \State \textbf{Phase I. Select faults to absorb}
        \State $F_{\mathrm{cand}}\gets N(\partial C)\setminus F_C$
        \State $v_f\gets w_f+
            \min_{d\in\partial C\cap N(f)}\mathrm{dist}[d]$
            \quad $\forall f\in F_{\mathrm{cand}}$
        \State $F_{\mathrm{sel}}\gets
            \operatorname{Min}_{\beta}(F_{\mathrm{cand}},v),
            \quad F_{\mathrm{abs}}\gets
            [\,f\in F_{\mathrm{sel}}\mid\tau_f\le t\,]$

        \State \textbf{Phase II. Merge and update}
        \State $\mathcal C_{\mathrm{merge}}\gets\{C\}\cup
            \{K\in\mathcal C\mid D_K\cap N(F_{\mathrm{abs}})
            \ne\varnothing\}$
        \State $C.\mathit{wake}\gets
            \max\bigl(\{t\}\cup\tau(F_{\mathrm{sel}})
            \cup\{K.\mathit{wake}\mid K\in\mathcal C_{\mathrm{merge}}\}\bigr)$
        \State $q\gets C.\mathit{valid}$
        \If{$F_{\mathrm{abs}}\ne\varnothing$}
            \State $I\gets N(F_{\mathrm{abs}})\setminus
                \bigcup_{K\in\mathcal C_{\mathrm{merge}}}D_K$
            \State $(\mathrm{RREF}_C,C.\mathit{valid},Z_{\mathrm{new}})
                \gets \Call{RREFUpdate}{\mathbf R,I,F_{\mathrm{abs}}}$
            \State $D_C\gets I\cup
                \bigcup_{K\in\mathcal C_{\mathrm{merge}}}D_K,
                \quad F_C\gets F_{\mathrm{abs}}\cup
                \bigcup_{K\in\mathcal C_{\mathrm{merge}}}F_K$
            \State $\partial C\gets
                \{d\in D_C\mid N(d)\setminus F_C\ne\varnothing\}, \mathcal C\gets
                (\mathcal C\setminus\mathcal C_{\mathrm{merge}})\cup\{C\}$
            \State $\mathrm{dist}[d]\gets\min(\mathrm{dist}[d],v_f)$
                \quad $\forall f\in F_{\mathrm{abs}},\ d\in N(f)$
            \State $g\gets\Call{CalculateGap}{g,Z_{\mathrm{new}}}$
            \State \textbf{if} $P.\mathrm{Reject}(g)$
                \textbf{then return} \textsc{Reject}
        \EndIf
        \State $C.\mathit{left}\gets
            \begin{cases}
                0, & \neg C.\mathit{valid},\\
                \eta, & C.\mathit{valid}\land\neg q,\\
                C.\mathit{left}-1, & \text{otherwise}.
            \end{cases}$
    \EndWhile
\EndFor
\State \Return \textsc{Accept}
\end{algorithmic}
\end{algorithm}

\subsubsection{Cluster Grow and Merge}
Algorithm~\ref{alg:pge} maintains clusters on the detector--fault
bipartite graph of $H$. Each cluster $C$ stores its detectors $D_C$,
absorbed faults $F_C$, boundary $\partial C$, incremental RREF state,
and growth-control state. As each syndrome round $s_t$ arrives,
the record $S$ is updated, and each newly fired detector $d$ seeds
a cluster with $D_C=\{d\}$ and $F_C=\varnothing$.
Let $N(v)$ denote the neighbors of node $v$, and $N(A)$ the union
of neighbors of nodes in $A$. The cluster boundary consists of
detectors in $D_C$ connected to at least one fault outside $F_C$:
\begin{equation}
    \partial C=\{d\in D_C\mid N(d)\setminus F_C\ne\varnothing\}.
    \label{eq:pge-cluster-boundary}
\end{equation}
Cluster grows by selecting up to $\beta$ candidate faults adjacent
to the cluster boundary and absorbs them together with their
neighboring detectors. Clusters sharing these detectors are merged
by uniting their detector and fault sets and combining their RREF
states, after which the boundary is updated.

Fault selection uses virtual weights to capture the accumulated
prior cost of a fault chain extending from a fired detector.
Extending such a chain requires additional faults to occur jointly,
reducing its probability under independent fault priors.
Detector distances $\mathrm{dist}[d]$ are initialized to zero at
seeds and infinity elsewhere. Each candidate
$f\in N(\partial C)\setminus F_C$ receives $v_f=w_f+
    \min_{d\in\partial C\cap N(f)}\mathrm{dist}[d].
    \label{eq:pge-virtual-weight}$
The lowest-weight $\beta$ candidates are selected, and absorbing $f$
propagates its cost through
$\mathrm{dist}[d]\gets\min(\mathrm{dist}[d],v_f)$
for $d\in N(f)$.

For just-in-time execution, fault $f$ becomes available at
$\tau_f=\max_{d\in N(f)}\tau_d$, where $\tau_d$ is the arrival
round of detector $d$'s outcome. Candidates are selected regardless of
availability, but only those with $\tau_f\le t$ are absorbed.
After absorption and merging, the cluster's wake round is set to
the maximum of the current round, the selected faults' availability
rounds, and the merged clusters' wake rounds. The cluster pauses
if necessary and resumes growth when the syndrome stream reaches
this round, preventing it from bypassing pending lower-weight
candidates for already available higher-weight faults.
\subsubsection{Overgrow Mechanism}
Once a cluster becomes valid, its absorbed faults admit a
syndrome-compatible explanation, so growth could stop if finding
a feasible solution were the sole objective. However, validity
does not require redundant fault combinations that close into
cycles, particularly those with nonzero logical action connecting
distinct logical classes. Further growth explores additional
fault chains beyond those needed for consistency, potentially
completing such cycles and revealing alternative logical
explanations. PGE therefore performs $\eta$ additional growth
steps after a cluster becomes valid. This tunable budget controls
the extent of ambiguity exploration and provides a design space
for balancing computational cost, acceptance rate, and logical
error rate; $\eta=0$ stops growth at validity.

\subsection{Incremental RREF Update}
\label{sec:algorithm:RREF}
\begin{algorithm}[t]
\caption{Incremental RREF Update (\textsc{RREFUpdate})}
\label{alg:rref-update}
\small
\algrenewcommand\algorithmicrequire{\textbf{Input:}}
\algrenewcommand\algorithmicensure{\textbf{Output:}}
\begin{algorithmic}[1]
\Require $\mathbf R=(\mathrm{RREF}_{K_j})_{j=1}^{m}$,
         new detector indices $I$, faults $F_{\mathrm{abs}}$
\Ensure Updated $\mathrm{RREF}_C$, validity,
        new basis columns $Z_{\mathrm{new}}$
\Statex \textbf{Shared data:} parity-check matrix $H$,
        syndrome record $S$
\Statex \textbf{RREF state:}
        $(U_C,T_C,\widetilde{s}_C,\mathcal P_C,\pi_C,Z_C)$

\State \textbf{Phase I. Merge cluster states}
\State $U_C\gets\operatorname{diag}(U_{K_1},\ldots,U_{K_m}),
        \quad T_C\gets\operatorname{diag}(T_{K_1},\ldots,T_{K_m})$
        \label{alg:rref-merge-start}
\State $Z_C\gets\operatorname{diag}(Z_{K_1},\ldots,Z_{K_m}),
        \quad \widetilde{s}_C\gets
        [\,\widetilde{s}_{K_1}^{\mathsf T}\;\cdots\;
           \widetilde{s}_{K_m}^{\mathsf T}\,]^{\mathsf T}$
\State $\mathcal P_C\gets\bigcup_{j=1}^{m}\mathcal P_{K_j},
        \quad \pi_C\gets\bigcup_{j=1}^{m}\pi_{K_j},
        \quad k\gets\operatorname{ncols}(Z_C)$
        \label{alg:rref-merge-end}

\State \textbf{Phase II. Extend and transform}
\State $U_C\gets
        \begin{bmatrix}U_C\\0\end{bmatrix},
        \quad T_C\gets
        \begin{bmatrix}T_C&0\\0&\mathbf I_{|I|}\end{bmatrix},
        \quad \widetilde{s}_C\gets
        \begin{bmatrix}\widetilde{s}_C\\S[I]\end{bmatrix}$
        \label{alg:rref-extend}
\State $M_C\gets T_C[\,h_f\,]_{f\in F_{\mathrm{abs}}}$
        \label{alg:rref-transform}

\State \textbf{Phase III. Absorb faults}
\For{$f$ in $F_{\mathrm{abs}}$, in order}
    \State $a_C\gets M_C[:,f],
        \quad U_C\gets[\,U_C\;\;a_C\,],
        \quad Z_C\gets[\,Z_C^{\mathsf T}\;\;\mathbf 0\,]^{\mathsf T}$
        \label{alg:rref-append}
    \If{$(a_C)_i=0\quad\forall i\notin\mathcal P_C$}
        \label{alg:rref-dependency}
        \hspace{0.5em}\textit{// Linearly dependent}
        \State $z\gets e_f\oplus
            \bigoplus_{i\in\mathcal P_C}
                (a_C)_i e_{\pi_C(i)},
               \quad Z_C\gets[\,Z_C\;\;z\,]$
               \label{alg:rref-basis}
        \label{alg:rref-z expression}
    \Else
        \hspace{0.5em}\textit{// Linearly independent}
        \State $r\gets
            \min\{i\notin\mathcal P_C\mid(a_C)_i=1\}$
            \label{alg:rref-pivot}
        \For{$i\ne r$ with $(a_C)_i=1$}
            \State $(U_C)_{i,:}\gets
                    (U_C)_{i,:}\oplus(U_C)_{r,:}$
                    \label{alg:rref-eliminate-start}
            \State $(T_C)_{i,:}\gets
                    (T_C)_{i,:}\oplus(T_C)_{r,:}$
            \State $(M_C)_{i,>f}\gets
                    (M_C)_{i,>f}\oplus(M_C)_{r,>f}$
                    \label{alg:rref-update-pending}
            \State $(\widetilde{s}_C)_i\gets
                    (\widetilde{s}_C)_i\oplus(\widetilde{s}_C)_r$
                    \label{alg:rref-eliminate-end}
        \EndFor
        \State $\mathcal P_C\gets\mathcal P_C\cup\{r\},
                \quad\pi_C(r)\gets f$
                \label{alg:rref-register-pivot}
    \EndIf
\EndFor

\State $C.\mathit{valid}\gets
        [\,(\widetilde{s}_C)_i=0
           \quad\forall i\notin\mathcal P_C\,],
        \quad Z_{\mathrm{new}}\gets Z_C[:,\,k+1:\mathrm{end}]$
        \label{alg:rref-output}
\State \Return $(\mathrm{RREF}_C\gets
        (U_C,T_C,\widetilde{s}_C,\mathcal P_C,\pi_C,Z_C),C.\mathit{valid},Z_{\mathrm{new}})$
        \label{alg:rref-state}
        \label{alg:rref-return}
\end{algorithmic}
\end{algorithm}
\subsubsection{RREF Representation and Invariants}
As faults are absorbed, PGE updates syndrome consistency and
the nullspace basis by reusing the existing elimination state
rather than recomputing it from scratch. Each cluster maintains
an invertible row transformation
$T_C\in\mathbb F_2^{|D_C|\times|D_C|}$ such that
\begin{equation}
    U_C=T_CH_C,\qquad
    \widetilde{s}_C=T_Cs_C
    \label{eq:pge-rref-state}
\end{equation}
where $U_C$ is in reduced row-echelon form(RREF) up to row permutation.
Let $\mathcal P_C$ denote its pivot rows and $\pi_C(i)$ the fault
column associated with pivot row $i$. The pivot columns are unit
vectors, while all nonpivot rows are zero:
\begin{equation}
        (U_C)_{:,\pi_C(i)}=\mathbf e_i
            \quad(i\in\mathcal P_C), \qquad
        (U_C)_{i,:}=0
            \quad(i\notin\mathcal P_C),
    \label{eq:pge-pivot-structure}
\end{equation}
where $\mathbf e_i$ is the unit vector at coordinate $i$.
Consequently,
\begin{equation}
    \operatorname{im}(U_C)
    =
    \{y\in\mathbb F_2^{|D_C|}
      \mid y_i=0\ \forall i\notin\mathcal P_C\}.
    \label{eq:pge-column-space}
\end{equation}
Invertibility of $T_C$ gives $ H_Ce_C=s_C
    \iff T_CH_Ce_C=T_Cs_C
    \iff U_Ce_C=\widetilde{s}_C.$
Hence, the solvability of $H_Ce_C=s_C$ is characterized by
\begin{equation}
        C.\mathit{valid}
        \iff \widetilde{s}_C\in\operatorname{im}(U_C)
        \iff (\widetilde{s}_C)_i=0
            \quad\forall i\notin\mathcal P_C.
    \label{eq:pge-validity}
\end{equation}
The transformation also preserves the nullspace,
$\ker U_C=\ker H_C$, allowing both tasks to share the elimination
state. Algorithm~\ref{alg:rref-update} explicitly includes $U_C$
to illustrate this structure, but it need not be stored or updated
in an implementation, since subsequent computations use $T_C$,
the pivot information, the transformed syndrome, and incoming
fault columns.
\subsubsection{Incremental Fault Absorption}
Let $h_f$ denote the parity-check column of the incoming fault $f$,
restricted and ordered to the cluster's detector rows after merging
and detector extension. Appending $h_f$ gives
$H_C^+=[\,H_C\;\;h_f\,]$, increasing the column dimension from
$n=|F_C|$ to $n+1$. Any vector $z^+\in\ker H_C^+$ can therefore
be partitioned as $z^+=(x^{\mathsf T},b)^{\mathsf T}$, where
$x\in\mathbb F_2^n$ contains the original coordinates and
$b\in\mathbb F_2$ is the new one. Its nullspace condition is
\begin{equation}
    H_C^+z^+=H_Cx\oplus b h_f=0
    \iff H_Cx=b h_f.
    \label{eq:pge-column-nullspace}
\end{equation}
If $h_f$ is linearly independent of the existing columns,
\eqref{eq:pge-column-nullspace} forces $b=0$ and
$x\in\ker H_C$, so the new nullspace is exactly the
zero-extension of the old one. If $h_f$ is dependent, choose $x_0$ satisfying $H_Cx_0=h_f$.
Then $H_Cx=b h_f=bH_Cx_0$, so
$u=x\oplus b x_0\in\ker H_C$, giving
\begin{equation}
    \ker H_C^+
    =
    \left\{
        \begin{bmatrix}x\\b\end{bmatrix}=
        \begin{bmatrix}u\\0\end{bmatrix}
        \oplus b\begin{bmatrix}x_0\\1\end{bmatrix}
        \;\middle|\;
        u\in\ker H_C,\ b\in\mathbb F_2
    \right\}.
    \label{eq:pge-nullspace-extension}
\end{equation}
Thus, a dependent
column introduces exactly one new basis vector. To test dependency, define $a_C=T_Ch_f$, then $H_Cx=h_f\Leftrightarrow U_Cx=a_C$. Applying the same solvability
criterion as \eqref{eq:pge-validity} yields
\begin{equation}
    h_f\in\operatorname{im}(H_C)
    \Leftrightarrow a_C\in\operatorname{im}(U_C)
    \Leftrightarrow (a_C)_i=0\quad\forall i\notin\mathcal P_C,
    \label{eq:pge-dependency}
\end{equation}
which gives the branch condition in
Algorithm~\ref{alg:rref-update},
line~\ref{alg:rref-dependency}.

\noindent\textbf{Dependent column.}
Set $x_0=\bigoplus_{i\in\mathcal P_C}
(a_C)_i\mathbf e_{\pi_C(i)}$.
Because each pivot column satisfies
$U_C\mathbf e_{\pi_C(i)}=\mathbf e_i$, and $(a_C)_i=0$ for $i\notin\mathcal P_C$,
\begin{equation}
        U_Cx_0
        =\bigoplus_{i\in\mathcal P_C}
            (a_C)_i U_C\mathbf e_{\pi_C(i)}
        =\bigoplus_{i\in\mathcal P_C}
            (a_C)_i\mathbf e_i=a_C.
    \label{eq:pge-dependent-solution}
\end{equation}
Thus $H_Cx_0=h_f$, giving the new basis vector
\begin{equation}
    z=\begin{bmatrix}x_0\\1\end{bmatrix}
     =\mathbf e_f\oplus
       \bigoplus_{i\in\mathcal P_C}
           (a_C)_i\mathbf e_{\pi_C(i)},
    \label{eq:pge-new-basis-vector}
\end{equation}
where the final expression uses coordinates of the enlarged
fault set. Equation~\eqref{eq:pge-nullspace-extension}
therefore justifies zero-padding the old basis and appending $z$
(Algorithm~\ref{alg:rref-update},
lines~\ref{alg:rref-append} and~\ref{alg:rref-basis}).

\noindent\textbf{Independent column.}
Choose a nonpivot row $r$ with $(a_C)_r=1$
(line~\ref{alg:rref-pivot}).
Since $(U_C)_{r,:}=0$, row $r$ of $[\,U_C\;\;a_C\,]$
is $[\,0\;\;1\,]$. XORing this row into every other row with
a nonzero new-column entry clears that entry without changing
any existing column. If $E_C$ denotes these invertible row
operations, then
\begin{equation}
    U_C^+=E_C[\,U_C\;\;a_C\,]=[\,U_C\;\;\mathbf e_r\,],
    \qquad T_C^+=E_CT_C.
    \label{eq:pge-pivot-insertion}
\end{equation}
The new column is therefore a pivot at row $r$, yielding
$\mathcal P_C^+=\mathcal P_C\cup\{r\}$ and $\pi_C^+(r)=f$
(line~\ref{alg:rref-register-pivot}).
Preserving the syndrome invariant similarly requires
$\widetilde{s}_C^+=E_C\widetilde{s}_C$.
These simultaneous row updates appear in
lines~\ref{alg:rref-eliminate-start}--\ref{alg:rref-eliminate-end}.
The nullspace remains the zero-extended old nullspace,
as established above. For batch absorption, Algorithm~\ref{alg:rref-update} computes
$M_C=T_C[\,h_f\,]_{f\in F_{\mathrm{abs}}}$ once
(line~\ref{alg:rref-transform}) and processes its columns
sequentially. Each pivot insertion applies the same row operations
to the unprocessed columns of $M_C$
(line~\ref{alg:rref-update-pending}), keeping them consistent
with the updated transformation.

\subsubsection{Cluster Merging and Detector Extension}
Each cluster contains the full detector support of its absorbed
faults. Existing fault columns therefore have no support in other
clusters, giving:
\begin{equation}
    H_C=
    \begin{bmatrix}
        H_{K_1} & & 0\\
        & \ddots &\\
        0 & & H_{K_m}
    \end{bmatrix}.
    \label{eq:pge-merged-system}
\end{equation}
Its row transformation and nullspace basis inherit the same disjoint block
structure: elimination acts independently within each block, and
$\ker H_C=\bigoplus_{j=1}^{m}\ker H_{K_j}$.
This justifies merging the existing states without further
elimination (Algorithm~\ref{alg:rref-update},
lines~\ref{alg:rref-merge-start}--\ref{alg:rref-merge-end}). New detector indices $I$ likewise introduce zero rows in all
existing fault columns. Therefore:
\begin{equation}
    {\widetilde{s}_C}^{+}
    =T_C^+\begin{bmatrix}
        s_C\\S[I]
    \end{bmatrix}=
    \begin{bmatrix}
        T_C&0\\
        0&\mathbf I_{|I|}
    \end{bmatrix}
    \begin{bmatrix}
        s_C\\S[I]
    \end{bmatrix}
    =
    \begin{bmatrix}
        T_Cs_C\\S[I]
    \end{bmatrix}
    =
    \begin{bmatrix}
        \widetilde{s}_C\\S[I]
    \end{bmatrix},
    \label{eq:pge-syndrome-extension}
\end{equation}
justifying the direct concatenation of the transformed syndrome
(Algorithm~\ref{alg:rref-update}, line~\ref{alg:rref-extend}).
These zero rows leave the existing nullspace unchanged; incoming
fault columns are then absorbed using the updates derived above.

\subsection{Gap Calculation}
\label{sec:algorithm:gap calculation}
Algorithm~\ref{alg:pge} maintains binary gaps
$g_j\in\{0,\infty\}$, initialized to $\infty$.
For each new basis vector $z$, \textsc{CalculateGap} sets
$g_j\gets0$ wherever $(Lz)_j=1$.
By Lemma~\ref{lem:pge-basis-sufficiency}, checking basis vectors
suffices to detect logical ambiguity in the explored fault space.
Policy $P$ rejects when any monitored $g_j=0$,
requiring only one ambiguity flag per observable.

\noindent\textbf{Monotonicity.}
Existing nullspace vectors retain their logical actions under
growth and merging, so each $g_j$ remains zero once updated.
This monotonicity guarantees that further exploration cannot
reverse rejection, enabling early termination.

\section{PGE Hardware Architecture}
\label{sec:hardware architecture}
\begin{figure*}
    \centering
    \includegraphics[width=515.52pt]{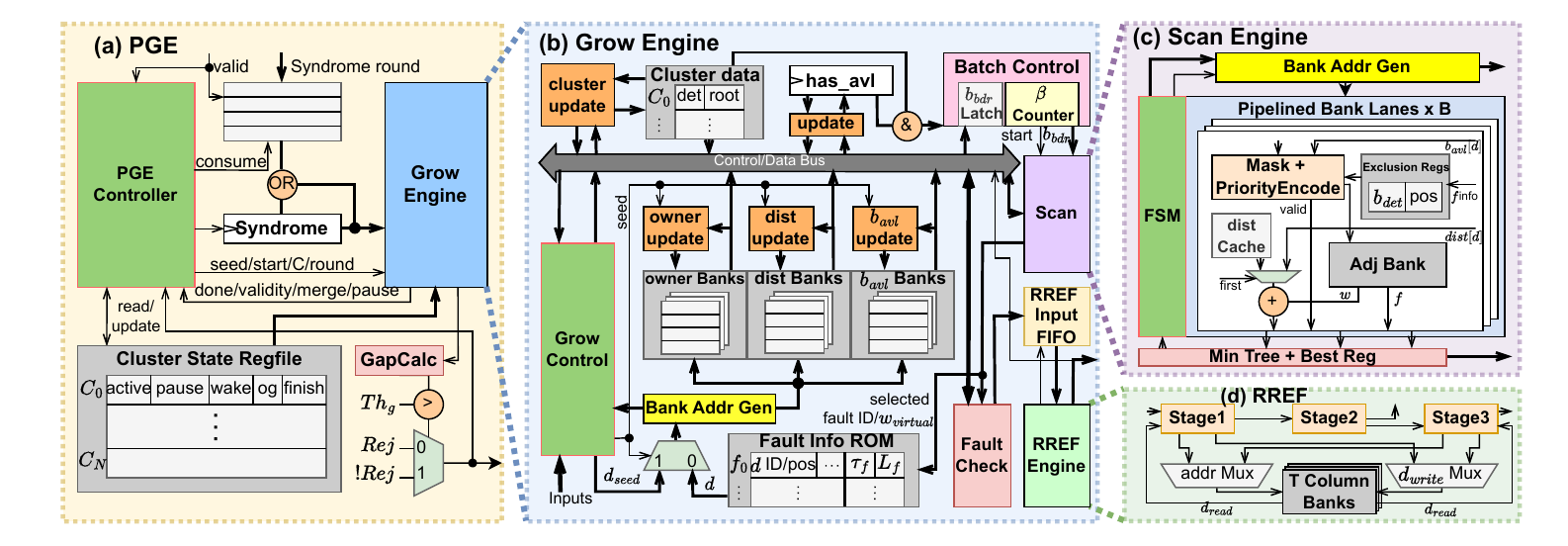} 
    \caption{\textbf{PGE hardware architecture.}
(a) Top-level control with syndrome buffering and cluster scheduling.
(b) Grow Engine integrating fault selection, state updates, and RREF processing.
(c) Scan Engine with parallel pipelined bank lanes.
(d) Three-stage RREF Engine with shared $T$ column banks.
Gray blocks denote memories and register files; stacked blocks indicate banked storage.
The control/data bus summarizes inter-module connections.}
    \label{fig:pge hardware arch overall}
    \Description{}
\end{figure*}
Figure~\ref{fig:pge hardware arch overall} presents the PGE hardware architecture. Our central design principle is to decouple DEM connectivity and fault weights from the computational datapath, storing them together with configurable algorithm parameters in memories and registers. This separation allows the same hardware to support different codes, protocols, and noise models, while providing a foundation for accommodating DEM changes during operation.
\begin{figure}[t]
    \centering
    \includegraphics[width=\linewidth]{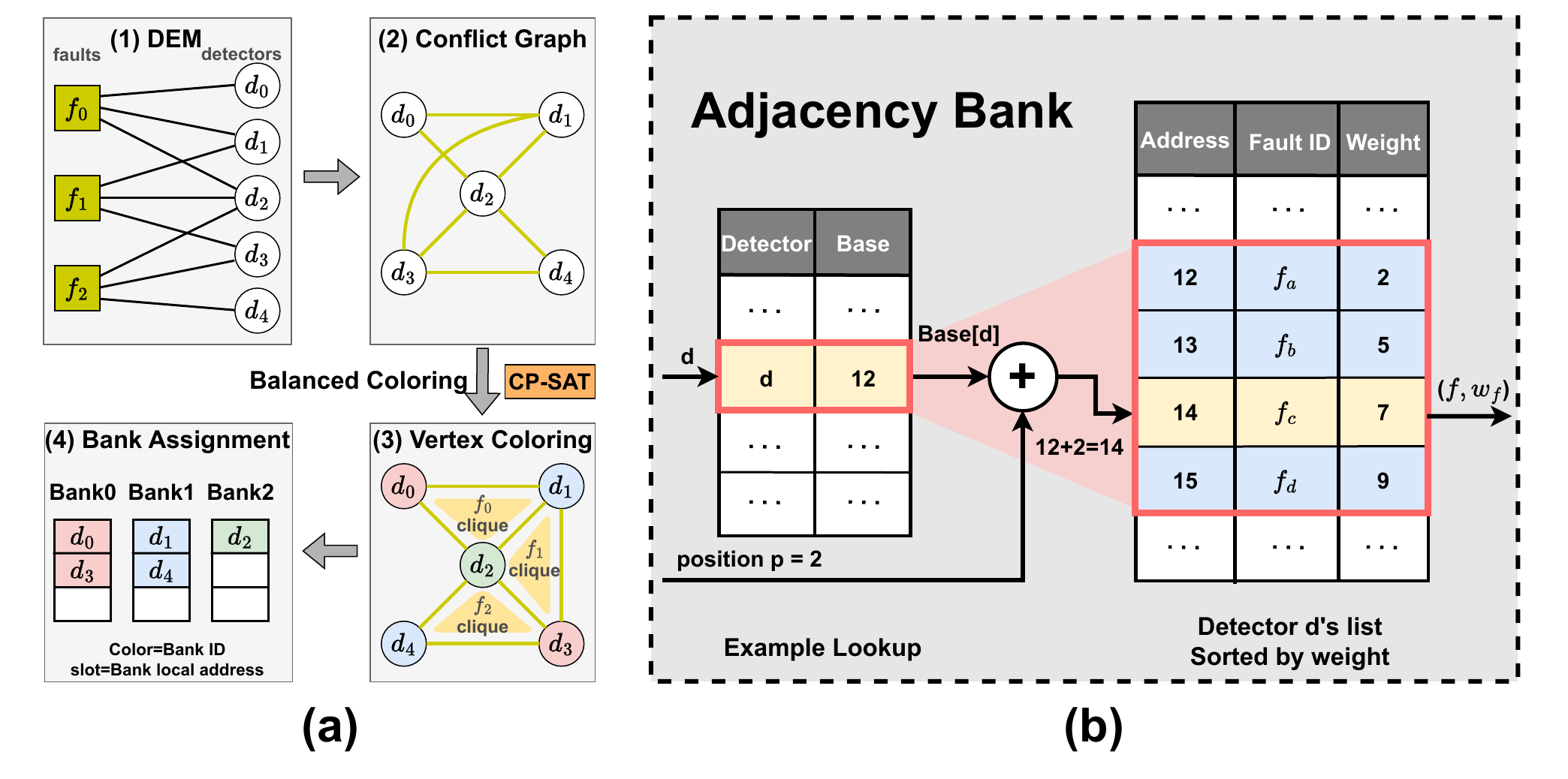}
    \caption{DEM memory organization. (a) Offline bank assignment. (b) Adjacency-bank layout with a two-hop lookup from detector ID to fault ID and prior weight.}
    \label{fig:bank partition}
\end{figure}
\subsection{Algorithm-Hardware Co-Design}
We highlight two key algorithm–hardware co-design choices below.
\subsubsection{Global State Representation}
The algorithm maintains per-cluster algebraic state that expands and combines during growth and merging, and separate matrices require dynamic storage management and data relocation, complicating hardware implementation. However, distinct clusters have disjoint detector sets, allowing their transformations to coexist as independent blocks in a global matrix \(T\). We therefore store \(T\) and associated algebraic state in a fixed global detector index space, with masks identifying each cluster’s state. Merging combines these masks without relocating matrix data, while fault absorption updates state in place. This representation allows all clusters to share one RREF engine.
\subsubsection{Conflict-Free Memory Banking}
Our algorithm frequently accesses state associated with the detectors in $N(f)$ of a selected fault. For example, cluster growth checks their ownership to identify merge partners, and RREF transform the incoming fault column as
\begin{equation}
\label{eq:ac xor rep}
    a_C = T_C h_f = \bigoplus_{d \in N(f)} T_C[:,d],
\end{equation}
requiring the corresponding $T$ columns to be read and XORed. Therefore, we aim to assign the detectors in $N(f)$ to distinct memory banks to enable parallel access. However, general DEMs describe irregular hypergraphs with varying fault degrees and connectivity, so simple index-based banking cannot guarantee conflict-free access. We instead formulate bank assignment as a vertex-coloring problem, as shown in Figure~\ref{fig:bank partition}(a). From the detector--fault bipartite graph in (1), we construct a detector conflict graph in (2), connecting detectors that share a fault; each $N(f)$ thus forms a clique. In (3), we solve the coloring problem using general-purpose CP-SAT solver~\cite{perron_et_al:LIPIcs.CP.2023.3}. Mapping colors to banks in (4) places the detectors in each $N(f)$ in distinct banks. The bank count lower bound is $B \geq \max_f |N(f)|$. For a given $B$, we minimize the maximum bank depth $D_{\max}$ through balanced coloring. This reduces padding in the global detector index space of width $W=BD_{\max}$, particularly benefiting the $T$ matrix, which requires $W^2$ bits. We relabel each detector \(d\) as \(\operatorname{idx}(d)=\operatorname{offset}(d)B+\operatorname{bank}(d)\). With a power-of-two bank count, the bank and local offset are extracted directly from the low and high index bits. All detector-indexed memories and state share this bank assignment and index mapping.
\subsection{Just-In-Time Control and Scheduling}
As shown in Fig~\ref{fig:pge hardware arch overall}(a), syndrome buffering decouples incoming rounds from processing through a producer–consumer interface. The controller serially seeds clusters from detection events and schedules their growth one cluster at a time. A register-file entry for each cluster tracks its scheduling status and remaining overgrowth budget. The controller updates these entries using validity, merge, and pause feedback from the Grow Engine, decrementing the budget for growth steps taken after the cluster becomes valid.

\subsection{Grow Engine}
Figure~\ref{fig:pge hardware arch overall}(b) shows the Grow Engine, which seeds a cluster or performs one growth step. For each detector $d$, banked memories store its cluster-owner ID, distance $\mathrm{dist}[d]$, and availability bitstring $b_{\mathrm{avl}}[d]$, whose bits mark incident faults that remain unabsorbed. Seeding assigns the detector to a cluster, sets its distance to zero, and initializes the cluster's detector mask with that detector alone. Each cluster's $W$-bit detector mask $m_C$ marks the detectors in $D_C$, while a $W$-bit summary register $\mathrm{has\_avl}$ marks detectors with nonzero availability bitstrings. Their bitwise AND gives the boundary mask, $m_{\partial C}=m_C\land\mathrm{has\_avl}$. The Scan Engine sweeps this boundary to select one minimum-virtual-weight fault at a time, repeating up to $\beta$ times with previously selected faults excluded, implementing Phase~I of Algorithm~\ref{alg:pge}. For each selected fault $f$, the Fault Info ROM supplies its detector indices, positions within their availability bitstrings, arrival round $\tau_f$, and logical action $L_f$. Fault Check compares $\tau_f$ with the current round and reads detector ownership to identify merge partners. If the fault is absorbed, the conflict-free bank assignment enables parallel updates across $d\in N(f)$:
\begin{equation}
    b_{\mathrm{avl}}[d][p_f(d)] \gets 0,
    \quad \mathrm{dist}[d] \gets \min\!\left(\mathrm{dist}[d],v_f\right),
\end{equation}
where $p_f(d)$ is the fault's position in detector $d$'s incident-fault list. Ownership, cluster detector masks, and $\mathrm{has\_avl}$ are updated accordingly. Each absorbed fault also generates an RREF input containing its $W$-bit detector-support mask, newly introduced syndrome bits, logical action, and a bitmask marking the merged clusters. These inputs stream through the RREF Input FIFO as candidates are produced, forming a pipeline that overlaps per-fault state updates and RREF input preparation with subsequent boundary sweeps.

\subsection{Scan Engine}
Figure~\ref{fig:pge hardware arch overall}(c) shows the Scan Engine, with one pipelined lane per detector bank. It implements minimum-virtual-weight selection by exchanging the order of minimization in Algorithm~\ref{alg:pge}:
\begin{equation}
\min_{f\in F_{\mathrm{cand}}}v_f
=
\min_{d\in\partial C}
\left(
    \mathrm{dist}[d]
    +
    \min_{f\in N(d)\setminus F_C}w_f
\right).
\end{equation}
For fixed $d$, $\mathrm{dist}[d]$ is constant, so the inner minimum depends only on fault prior weights. We therefore sort each detector's incident-fault list offline and store it in its lane's adjacency bank. Priority-encoding $b_{\mathrm{avl}}[d]$, masked to exclude previously selected faults, then locates the minimum-weight eligible entry without scanning the list. Irregular DEMs, like those for cultivation, can have widely varying detector degrees, we therefore pack the sorted lists back-to-back in contiguous storage, avoiding per-detector padding. This is possible because Scan selects one fault at a time, only one entry per boundary detector is needed per sweep rather than all incident faults simultaneously. As shown in Fig~\ref{fig:bank partition}(b), a two-hop lookup reads the detector's base address, then the fault ID and weight at $\mathrm{Base}[d]+p$, where $p$ is the priority-encoded position. 

Each cycle, the Bank Address Generator uses the banked index mapping to issue one boundary detector per bank, clearing issued bits until the sweep is complete. A minimum tree selects the minimum across banks and sweep cycles. After the pipeline drains, Scan returns the result and repeats with selected faults excluded. Each lane caches distances during the first sweep and reuses them throughout the batch, allowing Grow's state updates to overlap selection without changing its distance snapshot.

\subsection{RREF Engine}

\begin{algorithm}[t]
\caption{Three-Stage Incremental RREF Engine (Hardware)}
\label{alg:hardware-rref}
\small
\begin{algorithmic}[1]
\Statex \textbf{Shared memory:} $T[\mathrm{bank}][\mathrm{offset}]$
\Statex \textbf{Notation:}
    $b_{*}$: bitstrings;
    $[*]$: array indices;
    $\langle*\rangle$: bit indices

\Procedure{Stage1}{fault stream}
    \For{each fault $i$ as $(b_f,b_C,b_s,L_f,C^*)$ arrives}
        \State \label{alg:hw-rref-split}
            $b_{\mathrm{new}}\gets b_f\land\neg b_{\mathrm{abs}},
            \quad b_{\mathrm{old}}\gets b_f\land b_{\mathrm{abs}},
            \quad b_{\mathrm{abs}}\gets b_{\mathrm{abs}}\lor b_f$
        \State \label{alg:hw-rref-merge}
            $b_{\mathrm{det}}[C^*]\gets b_{\mathrm{det}}[C^*]
            \lor b_{\mathrm{new}}
            \lor{\textstyle\bigvee_{C:b_C\langle C\rangle=1}}
            b_{\mathrm{det}}[C]$
        \State \label{alg:hw-rref-extend}
            $T[\mathrm{bank}_d][\mathrm{offset}_d]\gets1\ll d$
            \quad $\forall d:b_{\mathrm{new}}\langle d\rangle=1$, in parallel
        \State \label{alg:hw-rref-transform}
            $b_a[i]\gets b_{\mathrm{new}}\oplus
            {\textstyle\bigoplus_{d:b_{\mathrm{old}}\langle d\rangle=1}}
            T[\mathrm{bank}_d][\mathrm{offset}_d]$
        \State \label{alg:hw-rref-buffer}
            $b'_s\gets b'_s\lor b_s,
            \quad \ell[i]\gets L_f$
    \EndFor
\EndProcedure

\Statex
\Procedure{Stage2}
    {$b_a[\beta:1],\ell[\beta:1],b_{\mathrm{det}}[C^*],b'_s$}
    \State \label{alg:hw-rref-stage2-init}
        $b_{\widetilde{s}}\gets b_{\widetilde{s}}\lor b'_s,
        \quad b_{\mathrm{pivot}}[\beta:1]\gets0,
        \quad b_{\mathrm{elim}}[\beta:1]\gets0$
    \For{$i=1,\ldots,\beta$}
        \If{$(b_{\mathrm{free}}\land b_a[i])=0$}%
            \label{alg:hw-rref-dependency}
            \hspace{0.5em}\textit{// Linearly dependent}
            \State \label{alg:hw-rref-logical-check}
                $N_L\gets N_L+
                {\textstyle\bigvee_j}
                \bigl(\ell[i]\langle j\rangle\oplus
                \operatorname{parity}(b_L[j]\land b_a[i])\bigr)$
        \Else
            \hspace{0.5em}\textit{// Linearly independent}
            \State \label{alg:hw-rref-pivot}
                $r\gets\Call{PriorityEncode}
                {b_{\mathrm{free}}\land b_a[i]}$
            \State \label{alg:hw-rref-elim-masks}
                $b_{\mathrm{pivot}}[i]\gets1\ll r,\quad
                b_{\mathrm{elim}}[i]\gets
                b_a[i]\oplus b_{\mathrm{pivot}}[i]$
            \State \label{alg:hw-rref-update-pending}
                $b_a[k]\gets b_a[k]\oplus
                \bigl(b_a[k]\langle r\rangle
                \;?\;b_{\mathrm{elim}}[i]:0\bigr)$
                \quad $\forall k>i$
            \State \label{alg:hw-rref-update-syndrome}
                $b_{\widetilde{s}}\gets b_{\widetilde{s}}\oplus
                \bigl(b_{\widetilde{s}}\langle r\rangle
                \;?\;b_{\mathrm{elim}}[i]:0\bigr),
                \quad b_{\mathrm{free}}\gets
                b_{\mathrm{free}}\land\neg b_{\mathrm{pivot}}[i]$
            \State \label{alg:hw-rref-register-logical}
                $b_L[j]\gets b_L[j]\lor
                \bigl(\ell[i]\langle j\rangle
                \;?\;b_{\mathrm{pivot}}[i]:0\bigr)$
                \quad $\forall j$
        \EndIf
    \EndFor
    \State \label{alg:hw-rref-validity}
        $\mathit{valid}\gets
        [\,b_{\mathrm{det}}[C^*]\land b_{\mathrm{free}}
        \land b_{\widetilde{s}}=0\,]$
\EndProcedure

\Statex
\Procedure{Stage3}
    {$b_{\mathrm{det}}[C^*],
      b_{\mathrm{pivot}}[\beta:1],b_{\mathrm{elim}}[\beta:1]$}
    \For{each $d$ with $b_{\mathrm{det}}[C^*]\langle d\rangle=1$,
        bank-parallel}%
        \label{alg:hw-rref-sweep}
        \State \label{alg:hw-rref-read}
            $x\gets T[\mathrm{bank}_d][\mathrm{offset}_d]$
        \For{$i=1,\ldots,\beta$}
            \State \label{alg:hw-rref-fused-update}
                $x\gets x\oplus
                \bigl((x\land b_{\mathrm{pivot}}[i])\ne0
                \;?\;b_{\mathrm{elim}}[i]:0\bigr)$
        \EndFor
        \State \label{alg:hw-rref-writeback}
            $T[\mathrm{bank}_d][\mathrm{offset}_d]\gets x$
    \EndFor
\EndProcedure
\end{algorithmic}
\end{algorithm}
Fig~\ref{fig:pge hardware arch overall}(d) and Algorithm~\ref{alg:hardware-rref} summarize the three-stage RREF Engine.
\subsubsection{Stage 1}
This stage implements Phases I--II of Algorithm~\ref{alg:rref-update}. The input $b_f$ is the bitstring representation of $h_f$, while $b_{\mathrm{abs}}$ marks coordinates already incorporated into the RREF state. Their intersection and difference identify $b_{\mathrm{old}}$, whose transformation columns already exist, and $b_{\mathrm{new}}$, which requires identity extension (Algorithm~\ref{alg:hardware-rref}, line~\ref{alg:hw-rref-split}). The participation mask $b_C$ selects the detector masks combined into $b_{\mathrm{det}}[C^*]$ (line~\ref{alg:hw-rref-merge}). Using Algorithm~\ref{alg:rref-update}'s identity extension and Eq.~\eqref{eq:ac xor rep},
\begin{equation}
a_C=
\begin{bmatrix}
T_C^{\mathrm{old}}&0\\
0&\mathbf I
\end{bmatrix}
\begin{bmatrix}
h_f^{\mathrm{old}}\\
h_f^{\mathrm{new}}
\end{bmatrix}
=
\begin{bmatrix}
T_C^{\mathrm{old}}h_f^{\mathrm{old}}\\
h_f^{\mathrm{new}}
\end{bmatrix}
\end{equation}
This gives the transformed-column update in Algorithm~\ref{alg:hardware-rref}, line~\ref{alg:hw-rref-transform}. New columns are initialized to $e_d=1\ll d$ (line~\ref{alg:hw-rref-extend}), but contribute directly through $b_{\mathrm{new}}$, avoiding a write-then-read dependency. Since each fault's detectors occupy distinct banks, new-column writes and existing-column reads target disjoint banks and proceed concurrently. Stage 1 processes faults as they arrive, buffering transformed columns, logical actions $\ell[i]$, and accumulated new syndrome $b'_s$ for Stage 2.

\subsubsection{Stage 2}
Stage2 implements Phase III of Algorithm~\ref{alg:rref-update} without iterating over individual target rows. The pivot-free bitstring $b_{\mathrm{free}}$ encodes the complement of $\mathcal P_C$, so $b_{\mathrm{free}}\land b_a[i]$ identifies nonzero entries outside existing pivot coordinates. A zero result implements the algorithm's dependency test; otherwise, priority encoding selects the new pivot $r$. For an independent column, Algorithm~\ref{alg:rref-update} XORs row $r$ into every other row containing a nonzero entry in $a_C$. We encode the pivot and these target rows as $b_{\mathrm{pivot}}[i]=e_r$ and $b_{\mathrm{elim}}[i]=b_a[i]\oplus e_r$.
For any column bitstring $x$, all target bits toggle exactly when its pivot bit is one. Thus, the entire row-update loop becomes a conditional bitwise XOR:
\begin{equation}
    x'=x\oplus
    \bigl(x\langle r\rangle\;?\;b_{\mathrm{elim}}[i]:0\bigr).
\end{equation}
This updates pending columns and the transformed syndrome $b_{\widetilde{s}}$ in parallel across detector coordinates. The same masks are retained for Stage 3, avoiding $T$-memory accesses during classification. For a dependent column, Algorithm~\ref{alg:rref-update} constructs $z$ from the incoming fault and the pivot faults selected by $a_C$. Let $L_f=L[:,f]$ denote fault $f$'s logical-action vector. We store pivot logical labels as $b_L[j]\langle r\rangle=(L_{\pi_C(r)})_j$. Applying $L$ to the expression for $z$ in Algorithm~\ref{alg:rref-update} line~\ref{alg:rref-z expression} gives $(Lz)_j$ as 
\begin{equation}
    (L_{f_i})_j\oplus
      \bigoplus_{r\in\mathcal P_C}
      (a_C)_r(L_{\pi_C(r)})_j
    =\ell[i]\langle j\rangle\oplus
      \operatorname{parity}\!\left(b_L[j]\land b_a[i]\right)
\end{equation}
An OR across observables therefore detects logical ambiguity without explicitly constructing $z$. Finally, the cluster's validity condition becomes the mask test $b_{\mathrm{det}}[C^*]\land b_{\mathrm{free}}\land b_{\widetilde{s}}=0$.
\subsubsection{Stage 3}
Algorithm~\ref{alg:rref-update} updates $T$ for each independent fault. Stage 3 instead fuses the batch's updates into one bank-parallel sweep: each column is read once, processed by the ordered elimination masks, and written once. Only columns selected by $b_{\mathrm{det}}[C^*]$ are visited, since other clusters' columns are unaffected. Stage 2 directly returns validity and $N_L$ for gap evaluation before the sweep completes. The $T$ sweep here overlaps the next growth step's Scan sweep, with the RREF Input FIFO buffering faults until $T$ is ready, pipelining graph processing with matrix updates.
\section{Evaluation}
\subsection{Algorithm Evaluation}
We evaluate PGE on surface-code~\cite{Gidney2021stimfaststabilizer}, colour-code~\cite{lacroix2025scaling}, and bivariate-bicycle memory circuits~\cite{bravyi2024high}, as well as magic-state cultivation~\cite{gidney2024magicstatecultivationgrowing}, using Stim~\cite{Gidney2021stimfaststabilizer} samples under circuit-level uniform depolarizing noise. The Python hardware-algorithm model uses floating-point weights. Preliminary sweeps favored batch size \(\beta=4\); we therefore fix it and vary the more influential overgrowth budget \(\eta\). PGE uses full, undecomposed DEMs, except when supplementing cultivation’s existing post-selection, where it uses the modified matchable DEM. Syndromes are processed round by round; classical processing latency is evaluated separately in the hardware experiments. Each comparison uses the same shots and decoder outputs. We report accepted-shot LER, rejection rate, and round savings from early termination, with experiment-specific conditions defined below.
\subsubsection{Logical Error Suppression and Early Termination}
\label{sec:evaluation:case A}
\begin{figure}[t]
    \centering
    \includegraphics[width=\linewidth]{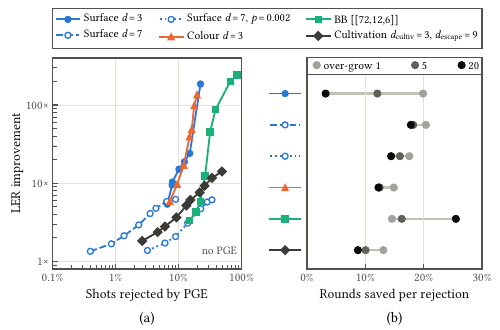}
    \caption{PGE post-selection ($p=10^{-3}$ unless noted).
(a) LER improvement versus rejection rate, varying overgrowth $\eta$.
(b) Rounds saved per rejection: $1-\mathbb{E}[r\mid\mathrm{reject}]/R$, with rejection round $r$ and total rounds $R$ of the protocol.}
    \label{fig:evaluation:case A}
\end{figure}
We first evaluate PGE as an additional online postselector, retaining each protocol's decoder and existing post-selection. Surface, colour, and BB memory circuits use PyMatching~\cite{pymatching}, Chromobius~\cite{gidney2023newcircuitsopensource}, and BP-OSD~\cite{roffe_decoding_2020}, respectively; cultivation retains its original post-selection and matching decoder.

Fig.~\ref{fig:evaluation:case A}(a) shows that increasing overgrowth trades higher rejection rates for lower accepted-shot LER across all four protocol families. At $\eta=5$, surface $d=3$, colour $d=3$, and BB $[[72,12,6]]$ reduce LER by $15.1\times$, $39.3\times$, and $12.4\times$, while rejecting 10.2\%, 15.0\%, and 26.5\% of shots, respectively. Larger distances generally reduce the benefit at a fixed exploration budget, while higher physical error rates increase rejection. Broadly similar trends occur across the tested families, so we use surface-code comparisons to illustrate these effects. Fig.~\ref{fig:evaluation:case A}(b) shows that rejection decisions become available before complete syndrome collection. Overgrowth affects termination timing differently across protocols: increasing $\eta$ from 1 to 20 raises round savings from 14.6\% to 25.5\% for BB, but lowers them from 19.9\% to 3.2\% for surface $d=3$. Deeper exploration can expose ambiguity earlier in some shots while adding rejections requiring later syndromes. Together, these results show that PGE identifies shots more likely to produce logical errors, reducing accepted-shot LER while enabling early termination.
\begin{figure}[t]
    \centering
    \includegraphics[width=\linewidth]{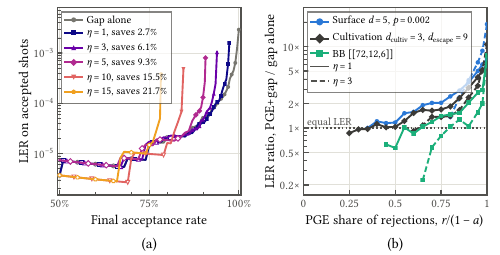}
    \caption{Sensitivity analysis of two-tier post-selection.
(a) Cultivation LER versus final acceptance; legends report decoder calls saved.
(b) LER ratio (PGE+gap / gap alone) at matched acceptance rate $a$, versus PGE's share of rejections $r/(1-a)$.
Each curve fixes the protocol and $\eta$, varying $a$; $r$ is PGE's rejection rate.
$p=10^{-3}$ unless noted.}
    \label{fig:evaluation:case C}
\end{figure}
\subsubsection{Sensitivity Analysis of Two-Tier Post-selection}
\label{sec:evaluation:case C}
We evaluate PGE as an online Tier-1 prefilter (Sec.~\ref{sec:motivation:opportunities}): only accepted shots proceed to decoding and confidence-based post-selection, so its rejection rate $r$ gives the fraction of decoder invocations saved. We sweep the confidence threshold for gap alone and, in the two-tier workflow, for each selected overgrowth size $\eta$. We use complementary gaps for surface-code memory and cultivation, and a BP+LSD cluster-based confidence score~\cite{Lee_2026} for BB.

Fig.~\ref{fig:evaluation:case C}(a) demonstrates the available operating points for cultivation. Each overgrowth setting provides fixed decoder savings, while the downstream threshold adjusts final acceptance and LER. At 94\% acceptance, $\eta=1$ saves 2.7\% of decoder calls with an LER ratio of 1.04; at 90\%, $\eta=3$ saves 6.1\% with comparable observed LER. Larger rejection budgets provide greater savings at lower acceptance targets. These results show that PGE+Confidence post-selection can reduce decoder calls while retaining output quality close to confidence filtering alone.

Fig.~\ref{fig:evaluation:case C}(b) examines what limits this benefit by expressing PGE rejection as a share of the total rejection budget. LER ratios at or below one indicate savings with equal or even lower LER. For BB at $\eta=1$, PGE handles 65\% of rejections and saves 15.1\% of decoder calls with an LER ratio of 1.04. However, LER rises sharply as PGE takes nearly the entire budget, leaving little room for downstream confidence filtering. The useful share differs across protocols and overgrowth settings. Thus, the target acceptance sets the total budget, and overgrowth determines its allocation to PGE; selecting the two together balances early decoder savings against the downstream filter's ability to improve output quality.

\begin{figure}[t]
    \centering
    \includegraphics[width=\linewidth]{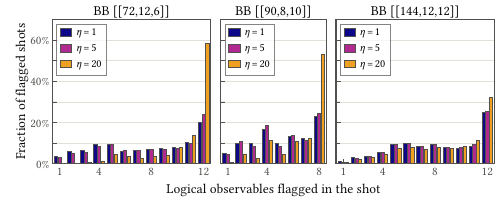}
    \caption{Number of logical observables flagged by PGE in BB Z-basis memories at $p=10^{-3}$, conditioned on at least one flag. Colours indicate overgrowth size $\eta$.}
    \label{fig:evaluation:per_obs}
\end{figure}
\subsubsection{Per-Logical-Observable Ambiguity}
\label{sec:evaluation:per-logical}
We illustrate PGE's per-observable ambiguity information using three BB Z-basis memory circuits. An observable is flagged when PGE finds a nullspace basis with nonzero action on it. Fig.~\ref{fig:evaluation:per_obs} shows the number of distinct flagged observables per shot, conditioned on at least one flag. At $\eta=1$ and 5, approximately 75--80\% of flagged shots have only a subset of their observables flagged across all three codes. Increasing $\eta$ to 20 shifts the distributions toward more simultaneous flags: all observables are flagged in 58.5\%, 53.4\%, and 32.2\% of flagged shots for $[[72,12,6]]$, $[[90,8,10]]$, and $[[144,12,12]]$, respectively. These results show that a block-level rejection can contain different ambiguity flags for individual observables. PGE exposes this distinction for finer-grained downstream decisions; application-specific uses are beyond our scope.

\begin{figure}[t]
    \centering
    \includegraphics[width=\linewidth]{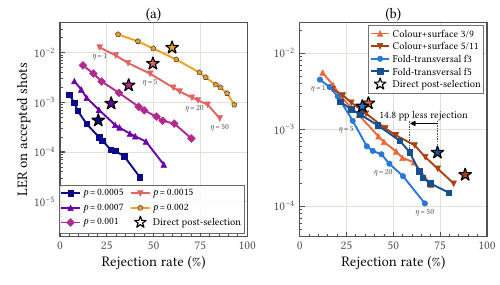}
    \caption{Tunable post-selection design space enabled by PGE. (a) Colour+surface cultivation $3/9$ at different noise rates. (b) Different cultivation protocols and distances at $p=10^{-3}$. Curves vary $\eta$; stars mark fixed direct-postselection points.}
    \label{fig:evaluation:caseB ler}
\end{figure}

\begin{figure}[t]
    \centering
    \includegraphics[width=\linewidth]{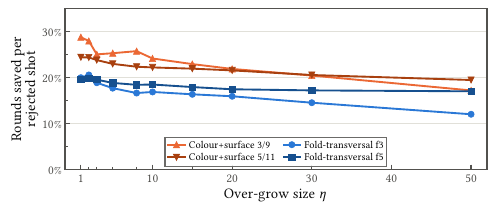}
    \caption{Mean rounds saved per rejection versus overgrowth $\eta$ across cultivation protocols and distances ($p=10^{-3}$).}
    \label{fig:evaluation:caseB save round}
\end{figure}
\subsubsection{Tunable Protocol Acceptance Policies}
\label{sec:evaluation:case B}
We next use PGE to replace the direct-postselection rules in colour+surface~\cite{gidney2024magicstatecultivationgrowing} and fold-transversal~\cite{gpvl-lg4c} cultivation. Unlike the additional filtering evaluated earlier, this changes the protocol's acceptance policy while retaining its quantum circuit: shots previously rejected by designated detector events can now be reconsidered using logical ambiguity. PGE processes the full DEM without the original detector mask or an additional confidence filter. To limit decoder-dependent effects, all policies are compared on the same shots using Tesseract~\cite{beni2025tesseractsearchbaseddecoderquantum}, an MLE decoder supporting general DEMs.

Fig.~\ref{fig:evaluation:caseB ler} shows how this replacement expands each fixed direct-postselection point into tunable operating points. For colour+surface cultivation $3/9$ in panel~(a), PGE achieves lower LER near the direct rule's rejection rate at every tested noise level. At $p=10^{-3}$, for example, $\eta=5$ reduces rejection from 36.7\% to 31.5\% while lowering LER from $2.22\times10^{-3}$ to $1.56\times10^{-3}$. Panel~(b) demonstrates this flexibility across protocols and distances: for fold-transversal $f5$, $\eta=10$ reduces rejection by approximately 14.8 percentage points at nearly unchanged LER. Increasing overgrowth generally trades higher rejection for lower LER, allowing the acceptance policy to be selected according to the required output reliability.

Fig.~\ref{fig:evaluation:caseB save round} shows that the modified acceptance policies retain early termination. Across the four circuits at $p=10^{-3}$, PGE saves an average of 12--29\% of rounds per rejected shot over the tested overgrowth settings. Savings generally decrease with greater overgrowth, adding termination timing to the rejection--LER tradeoff. Direct postselection rejects earlier, but fixes the acceptance policy. PGE therefore enables alternative protocol acceptance policies with adjustable reliability and rejection, while preserving online early termination.

\subsection{Hardware Evaluation}
\begin{figure}[t]
    \centering
    \includegraphics[width=\linewidth]{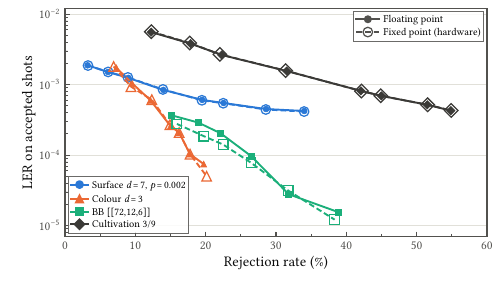}
    \caption{FP64 versus fixed-point rejection--LER tradeoffs.
Fixed point uses 4 fractional bits, 8-bit fault weights, and 16-bit virtual weights.
Points vary $\eta$; $p=10^{-3}$ unless noted.}
    \label{fig:evaluation:quantization}
\end{figure}

\subsubsection{Ablation Study of Quantization}
We compare \texttt{FP64} with the hardware's fixed-point configuration on identical shots and algorithm settings. Each fault weight $w$ is quantized offline as
\begin{equation}
q(w)=\min\!\left\{
\max\!\left[\operatorname{round}(2^f w),0\right],
2^{W_w}-2
\right\},
\end{equation}
where $f$ is the number of fractional bits and $W_w$ is the fault-weight width. The quantized weight is $\hat{w}=q(w)/2^f$. All-ones words represent infinity; finite additions saturate at the largest finite value. Quantization can change fault-selection order and hence the clusters explored, while the RREF's GF(2) operations remain exact. Fig.~\ref{fig:evaluation:quantization} shows that fixed-point rejection--LER curves closely follow \texttt{FP64} for surface, color, and cultivation circuits. BB exhibits larger verdict differences, possibly because quantization maps distinct weights to the same value, but its plotted tradeoff is not degraded. Thus, the selected hardware precision preserves overall post-selection effectiveness despite differences in individual shot decisions.

\begin{table}[t]
\centering
\caption{DEM characteristics, and FPGA implementation results with 16 banks.
Slash-separated entries follow the header order.
$\Delta_d$ and $\Delta_f$ denote maximum detector and fault degrees.}
\label{tab:evaluation:fpga}
\footnotesize
\setlength{\tabcolsep}{3pt}
\begin{tabular}{@{}lrrrr@{}}
\toprule
Circuit
& DEM structure
& Parameters
& FPGA resources
& $F_{\max}$ \\
& $|D|/|F|/\Delta_d/\Delta_f$
& $W/C$
& LUT(k)/FF(k)/BRAM
& (MHz) \\
\midrule
Surface $d3$ & 24/219/48/4       & 32/16   & 17.6/6.4/16.5    & 137.1 \\
Surface $d5$ & 120/1677/80/4     & 128/48  & 47.3/16.5/20.5   & 133.2 \\
Surface $d7$ & 336/5471/80/4     & 336/96  & 107.9/34.9/44    & 112.9 \\
Color $d3$   & 24/591/137/7      & 32/24   & 36.5/11.3/20     & 131.0 \\
Color $d5$   & 108/3557/260/9    & 112/48  & 83.0/24.7/42     & 110.8 \\
BB72         & 252/2232/35/6     & 256/96  & 87.4/29.2/28     & 123.3 \\
Cult.\ 3/9   & 382/6670/257/10   & 384/96  & 176.9/48.0/64    & 97.9  \\
Cult.\ 5/11  & 910/19720/1270/12 & 912/112 & 685.8/146.9/226  & 63.9  \\
\bottomrule
\end{tabular}
\end{table}
\subsubsection{FPGA Implementation Analysis}
We implement PGE on an AMD Versal Premium VP1902 using
Vivado 2024.2. Table~\ref{tab:evaluation:fpga} reports post-route
resources and timing for representative DEMs. All instances use
the same architecture, with detector capacity $W$ and cluster
capacity $C$ configured for each DEM. Other DEMs can be loaded
within these capacities and the hardware's connectivity limits.
We use full, undecomposed hypergraph DEMs, and get $F_{\max}$ from post-route timing. Across these instances, LUT usage ranges from 17.6k to 685.8k
and estimated $F_{\max}$ from 63.9 to 137.1~MHz. Resource
requirements depend on both DEM size and connectivity: the global
RREF state grows with $W$, while irregular detector degrees
increase adjacency storage and scanning logic. Cultivation
$5/11$ illustrates this combined cost, with 910 detectors and a
maximum detector degree of 1270. Routing accounts for 65--82\%
of critical-path delay, suggesting that improving placement
locality and reducing high-fanout connections could improve timing.

\begin{figure}[t]
    \centering
    \includegraphics[width=\linewidth]{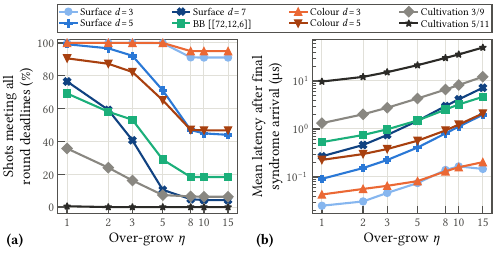}
    \caption{Streaming execution at $p=10^{-3}$ with $1\,\mu$s syndrome
intervals. (a) Shots meeting every round deadline.
(b) Mean latency after the final syndrome arrival for accepted shots.}
    \label{fig:evaluation:latency}
\end{figure}
\subsubsection{Streaming Execution and Decision Latency Analysis}
We use cycle-accurate simulation at each configuration's post-route
$F_{\max}$. Figure~\ref{fig:evaluation:latency} evaluates representative
configurations at $p=10^{-3}$ with $1\,\mu$s syndrome intervals.
Panel~(a) applies the strictest requirement: all clusters must be
paused or inactive, with no buffered round, before each subsequent
syndrome arrival. Early-rejected shots are checked only before
termination. This preserves the round-by-round execution of an
ideal zero-classical-latency model, since computation fits within
each syndrome interval.

Smaller DEMs and lower overgrowth more readily satisfy this
criterion; surface-code and color-code $d=3$ meet all deadlines
on every tested shot at $\eta\leq3$. However, the algorithm and
hardware also support syndrome arrivals during cluster growth,
so missing a deadline does not imply execution failure and throughput issue, for example, 
Panel~(b) measures the remaining latency after the final arrival
for accepted shots, at $\eta=1$, surface-code $d=7$ and
BB~$[[72,12,6]]$ meet all deadlines on 76.5\% and 69.2\% of shots,
yet their mean remaining latencies are only 0.27 and 0.53~$\mu$s.
Larger DEMs and overgrowth increase this decision latency. Meeting the strict criterion for larger DEMs at microsecond-scale
intervals relevant to superconducting platforms calls for further
hardware optimization or ASIC implementation. At $1$~ms intervals,
all tested circuits satisfy the criterion across the evaluated
settings, with $p$ up to 0.003, supporting all tested configurations
under millisecond-scale syndrome timing relevant to neutral-atom
platforms.
\section{Discussion and Future Work}
\label{sec:discussion}
\paragraph{Algorithm and hardware refinement.}
Preliminary tests suggest that clustering substantially affects
post-selection effectiveness, motivating improved growth and
merging strategies under a limited exploration budget.
Beyond binary ambiguity flags, we have explored scores that sum
fault prior weights within logically nontrivial nullspace basis
vectors. Initial results suggest finer-grained discrimination,
motivating richer ambiguity measures and acceptance policies.
Besides, PGE can be extended to support atom loss in Neutral-atom platforms. Supporting loss error may require real-time DEM updates and
corresponding changes to ongoing exploration. Decoupled DEM
storage provides a hardware foundation through fast reloads or
selection among preloaded configurations.
The current hardware grows clusters serially. Concurrent growth
could reduce execution cycles and help larger DEMs meet strict
microsecond round-by-round deadlines, requiring algorithm--hardware
co-design for cluster merging and shared-state access.

\paragraph{Beyond post-selection.}
PGE's per-observable ambiguity flags and future weighted
scores could inform downstream decoding and confidence estimation.
They could also provide decoding-free soft information for quantum
error mitigation in error-corrected circuits, for example, by
guiding the reweighting of measurement outcomes according to
estimated logical uncertainty.
Beyond classical post-processing, online ambiguity information
could guide scheduling and compilation, adapting resource
allocation and subsequent operations to estimated logical
uncertainty. At the protocol level, it could support adaptive
checks, additional verification, or continuation decisions,
motivating closer integration with quantum execution.

\section{Conclusion}
\label{sec:conclusion}
We presented PGE, an online logical-ambiguity evaluator and
dedicated hardware architecture for just-in-time post-selection.
Syndrome-guided clustering and incremental linear algebra enable
early rejection, while configurable DEM storage supports reuse
across codes and protocols. Our evaluation demonstrates improved
rejection--LER tradeoffs and reduced quantum execution through
early termination. Beyond additional filtering, PGE enables
tunable alternatives to protocol-defined rejection rules without
changing the quantum circuit.


\bibliographystyle{ACM-Reference-Format}
\bibliography{refs}

\end{document}